\documentclass{aa}  

\usepackage{graphicx}
\usepackage{txfonts}
\usepackage{stfloats}
\usepackage[colorlinks,citecolor=blue]{hyperref}
\usepackage{orcidlink}

\def\zpp{{\tt Zeltron++}}

\begin{document} 

\title{Exploring relativistic plasma astrophysics with the particle-in-cell code Zeltron++}

\titlerunning{Exploring relativistic plasma astrophysics with Zeltron++}

\author{Beno\^it Cerutti\inst{1}\orcidlink{0000-0001-6295-596X}}

\institute{Univ. Grenoble Alpes, CNRS, IPAG, 38000 Grenoble, France\\
           \email{benoit.cerutti@univ-grenoble-alpes.fr}
           }

\date{Received \today; accepted \today}

 
\abstract
{Particle-in-cell simulations have become a central tool in studying relativistic plasmas from first principles across a wide range of high-energy astrophysical phenomena. The advent of exascale computing opens new avenues for exploring the parameter space, large-scale separation effects, and the secular evolution of these systems, but it also poses significant technical challenges.}
{To this end, numerical codes must be adapted to leverage these new computing facilities. In this work, we introduce Zeltron++, a new special and general relativistic particle-in-cell code implemented in C++.}
{The code relies on the Kokkos libray for hardware-agnostic portability and on MPI for execution on distributed systems. Zeltron++ uses standard explicit particle pushers, the finite-difference time-domain field solver, and the zigzag charge-conserving current deposition scheme, both in curvilinear coordinates and in general relativity.}
{Zeltron++ achieves near-ideal parallel efficiency on both CPU and GPU architectures. The code also delivers excellent performance, down to a fraction of a nanosecond per particle pushed per time step on the most recent GPUs. Sorting the particle array in memory is also shown to improve performance by up to a factor of two. The code is validated against a series of astrophysically relevant benchmark tests.}
{Zeltron++ is ready to contribute to the exploration of the rapidly expanding field of relativistic plasma astrophysics in the exascale era.}


\maketitle


\section{Introduction}

Over the last two decades, particle-in-cell (PIC) simulations have been transformative for the field of relativistic plasma astrophysics. This numerical approach has the key advantage of capturing microphysical plasma processes from first principles, bringing new insights into how energy is dissipated and how particles are accelerated. Applications in high-energy astrophysics concern fundamental processes such as particle acceleration in relativistic shocks (e.g., \citealt{1992ApJ...391...73G, 2008ApJ...682L...5S, 2018MNRAS.477.5238P}), relativistic magnetic reconnection (e.g., \citealt{2001ApJ...562L..63Z, 2012ApJ...754L..33C, 2014ApJ...783L..21S}), and kinetic turbulence (e.g., \citealt{2017PhRvL.118e5103Z, 2018PhRvL.121y5101C, 2024NatCo..15.7026N}). In this context, studies have mostly been conducted in Cartesian boxes aimed at simulating a mesoscopic domain rather than a full astrophysical object. The main benefit of this local approach is that it isolates physical processes, and the setups are usually straightforward to implement; however, boundary conditions are often simplistic and feedback from the large-scale dynamics is missing. In contrast, global PIC models have also been developed, mostly in the context of relativistic magnetospheres such as pulsars (e.g., \citealt{2014ApJ...785L..33P, 2014ApJ...795L..22C, 2015MNRAS.448..606C}), magnetars (e.g., \citealt{2017ApJ...844..133C, 2026arXiv260917661M}), and black holes (e.g., \citealt{2019PhRvL.122c5101P, 2026ApJS..285...12G, 2026A&C....5701154M}). These setups are more difficult to implement and suffer from an unrealistically small separation of scales, but they provide invaluable insight into the formation of dissipative regions with realistic geometry, allowing the production of synthetic observables that can be directly compared with observations.

These breakthroughs have been possible thanks to the development of supercomputers and of massively parallel codes. The recent advent of exascale computing opens new opportunities to explore plasma astrophysics with unprecedented realism using PIC simulations. To take advantage of these new facilities, existing codes must be adapted or completely rewritten. One important challenge is the diversity of hardware- and manufacturer-specific programming models (e.g., CUDA for NVIDIA, HIP for AMD GPUs). The Kokkos C++ library addresses this issue by offering a hardware-agnostic programming model that enables flexible porting of codes across these architectures: a single source code can be compiled and run efficiently on CPUs or GPUs \citep{9485033}. This approach has been successfully adopted in several astrophysical codes, such as the MHD codes {\tt Idefix} \citep{2023A&A...677A...9L} and {\tt AthenaK} \citep{2026ApJS..283...27S}, and the PIC codes VPIC \citep{2022ITPDS..33..952B} and {\tt Entity} \citep{2026ApJS..285...11H}.

In this work, we present the \zpp\ code which is a complete rewrite in C++ with the Kokkos library of the {\tt Zeltron} PIC code \citep{2013ApJ...770..147C} and its extensions to curvilinear coordinates \citep{2015MNRAS.448..606C, 2016MNRAS.457.2401C} and to general relativity (GRPIC, \citealt{2019PhRvL.122c5101P}). The paper is organized as follows. Sect.~\ref{sect::methods} briefly presents numerical methods and overall integration scheme used for both the PIC and the GRPIC implementations. Sect.~\ref{sect::code} describes the programming strategy and Sect.~\ref{sect::performance} presents the performance of the code across a wide variety of hardware. The code is then validated against several classical benchmark problems of astrophysical relevance in Sect.~\ref{sect::benchmarks}.

\section{Numerical methods}\label{sect::methods}

\subsection{PIC}\label{sect::PIC}

The special-relativistic implementation of \zpp\ is based on its predecessor {\tt Zeltron} in its Cartesian \citep{2013ApJ...770..147C} and its curvilinear versions \citep{2015MNRAS.448..606C, 2016MNRAS.457.2401C}.

\subsubsection{Particle pusher}

The spirit of the PIC approach is to describe the plasma as a collection of point-like macroparticles representing a large number of physical particles with the same charge-over-mass ratio, $q/m$, and thus following the same trajectory in phase space. Each macroparticle is assigned a weight, $w$, which corresponds to number of physical particle it represents. For a pure electromagnetic PIC code, the equations of motion for each macroparticle to solve are
\begin{eqnarray}
\begin{aligned}
\frac{d\mathbf{u}}{dt} &= \frac{q}{m c}\left(\mathbf{E}+ \frac{\mathbf{u} \times\mathbf{B}}{\gamma}\right)\label{eq_newton},\\
\frac{d\mathbf{x}}{dt} &= \mathbf{v},
\end{aligned}
\end{eqnarray}
where $\mathbf{u}=\gamma\mathbf{v}/c$ is the normalized particle momentum, $\gamma=\sqrt{1+\mathbf{u}^2}$ is the particle Lorentz factor, and $\mathbf{E}$ and $\mathbf{B}$ are the electric and magnetic fields. The finite-difference time-centered formulations of these equations are given by
\begin{eqnarray}
\begin{aligned}
\frac{\mathbf{u}^{n+1/2}-\mathbf{u}^{n-1/2}}{\Delta t} &= \frac{q}{m c}\left(\mathbf{E}^{n}+ \frac{\mathbf{u}^{n}\times\mathbf{B}^{n}}{\gamma^{n}}\right),\\
\frac{\mathbf{x}^{n+1}-\mathbf{x}^{n}}{\Delta t} &= \frac{c\mathbf{u}^{n+1/2}}{\gamma^{n+1/2}},
\end{aligned}
\end{eqnarray}
where $\mathbf{u}^n = (\mathbf{u}^{n+1/2} + \mathbf{u}^{n-1/2})/2$. In these equations and throughout this paper, we use the convention $X^{n}$ for the quantity $X$ known at time $t^{n}= n \Delta t$, where $\Delta t$ is the time step. The particle position, $\mathbf{x}^n$, and momentum $\mathbf{u}^{n+1/2}$, are thus offset by half a time step. This leapfrog configuration is suitable for the classical relativistic particle integrators such as the Boris \citep{1991ppcs.book.....B}, the \citet{2008PhPl...15e6701V} or the \citet{2017PhPl...24e2104H} pushers. In this work, we only considered the Boris pusher.

In the regime where radiative losses are significant, the radiation-reaction force must also be accounted for in the equation of motion. In classical electrodynamics, the Landau-Lifshitz formulation of the radiation-reaction force is usually sufficient to describe the particle motion accurately, and its 3-vector form is given by \citep{1971ctf..book.....L}
\begin{equation}
\mathbf{g}\approx
\frac{2}{3}r_{\mathrm{q}}^{2}
\Bigl\{
\bigl[(\mathbf{E}+\boldsymbol{\beta}\times\mathbf{B})\times\mathbf{B}
+(\boldsymbol{\beta}\cdot\mathbf{E})\mathbf{E}\bigr]
-\gamma^{2}
\bigl[(\mathbf{E}+\boldsymbol{\beta}\times\mathbf{B})^{2}
-(\boldsymbol{\beta}\cdot\mathbf{E})^{2}\bigr]\boldsymbol{\beta}
\Bigr\}, \nonumber
\end{equation}
where $r_{\rm q}=q^2/mc^2$ is the classical radius of the particle, and $\boldsymbol{\beta}=\mathbf{v}/c$. To integrate the action of the radiation-reaction force, we follow the force-splitting method given by \citet{2010NJPh...12l3005T}.

\subsubsection{Current deposition}

The motion of charged macroparticles induces electric currents which enter as a source term in Maxwell's equations. In the PIC approach, the current density carried by each particle is deposited on the grid. This deposition must be done with care to maintain consistency between the electric field and the charge density via Gauss law to machine round-off precision. In \zpp, we use the ZigZag charge-conserving scheme \citep{2003CoPhC.156...73U}. This method consists in decomposing the particle trajectory into two segments connected together by a relay point if the particle has crossed at least one cell boundary within a time step. The current is then deposited for each segment on the nearest cells following a first-order linear shape factor.

\subsubsection{Maxwell solver}

The electromagnetic fields are evolved with the time-dependent Maxwell's equations,
\begin{eqnarray}
\begin{aligned}
\frac{\partial \mathbf{B}}{\partial t} &= - c\nabla\times\mathbf{E},\\
\frac{\partial \mathbf{E}}{\partial t} &=   c\nabla\times\mathbf{B} - 4\pi\mathbf{J},
\end{aligned}
\end{eqnarray}
where $\mathbf{J}$ is the total current density carried by the particles that is inferred during the current deposition step. Using the standard finite-difference time-domain method \citep{1966ITAP...14..302Y}, the discretized form of Maxwell's equations are given by
\begin{eqnarray}
\begin{aligned}
\frac{\mathbf{B}^{n+1/2} - \mathbf{B}^{n-1/2}}{\Delta t} &= -c\nabla\times\mathbf{E}^{n},\\
\frac{\mathbf{E}^{n+1} - \mathbf{E}^{n}}{\Delta t} &= c\nabla\times\mathbf{B}^{n+1/2} - 4\pi\mathbf{J}^{n+1/2},
\end{aligned}
\end{eqnarray}
where the electric field is known at full-integer time step and the magnetic field at half-integer step. To ensure a second-order accurate scheme in space, the field components must be dispatched on the cell edges for the electric field and the current density, and on the cell faces for the magnetic field. If $(i,j,k)$ are the cell indices along the $x$-, $y$-, and $z$-directions respectively, the field components are located at
\begin{eqnarray}
\begin{aligned}
&(E_x)_{i+1/2, j, k},~(E_y)_{i, j+1/2, k},~(E_z)_{i,j,k+1/2},\\
&(B_x)_{i, j+1/2, k+1/2},~(B_y)_{i+1/2, j, k+1/2},~(B_z)_{i+1/2,j+1/2,k}.
\end{aligned}
\end{eqnarray}
This configuration also ensures that $\boldsymbol{\nabla}\cdot\mathbf{B}=0$ is conserved to machine round-off precision. If $\Delta x$, $\Delta y$, and $\Delta z$ are the grid spacing in each direction, the Courant-Friedrichs-Lewy condition for numerical stability reads as
\begin{equation}
\left(c\Delta t\right)^2 \left(\frac{1}{\Delta x^2} + \frac{1}{\Delta y^2} + \frac{1}{\Delta z^2}\right) \leq 1.
\end{equation}

\subsubsection{Curvilinear coordinates}

\zpp\ also handles non-Cartesian coordinates, such as polar $(R,\phi)$, cylindrical $(R,\phi,z)$, and spherical $(r,\theta,\phi)$ coordinates. The methods described above were originally designed for Cartesian grids, but they can be adapted easily with a few precautions and additional steps. The particle pushers can be conserved as is, provided that particle positions and momenta are transformed into Cartesian coordinates beforehand, and then mapped back into the coordinate system after the push.

For the field solver, it is most convenient to consider the covariant form of Maxwell equations,
\begin{eqnarray}
\frac{\partial B^i}{\partial t} &=& -\frac{1}{\sqrt{h}} c\epsilon^{ijk} \partial_j E_k,\\
\frac{\partial E^i}{\partial t} &=&  \frac{1}{\sqrt{h}} \left(c\epsilon^{ijk} \partial_j B_k - 4\pi \sqrt{h} J^i\right),\label{eq::ampere_curvilinear}
\end{eqnarray}
where $h$ is the determinant of the spatial metric, $h=\det h_{ij}$, $\epsilon^{ijk}$ is the Levi-Civita symbol, $F^i$ and $F_i$ are the contravariant and the covariant components of the 3-vector field $\mathbf{F}$, respectively. In fact, \zpp\ solves Maxwell's equations in their covariant form by default such that the same solver can be used for a Cartesian grid or any other curvilinear coordinate system.

In Eq.~(\ref{eq::ampere_curvilinear}), the right-hand side of the equation has been deliberately factorized by $1/\sqrt{h}$ so that the term $\sqrt{h}J^i$ could appear. As noticed in \citet{2026ApJS..285...11H}, the classical current deposition schemes such as the ZigZag or \citet{2001CoPhC.135..144E} can be used without modifications in the curvilinear coordinate basis. Indeed, the deposition of currents involves the computation of fluxes which are inversely proportional to the cell volume, given by $\Delta V = \sqrt{h}\Delta x_1 \Delta x_2 \Delta x_3$, where $(x_1,x_2,x_3)$ are the curvilinear coordinates (e.g., $r,\theta,\phi$ in spherical coordinates). Hence, the term $\sqrt{h}J^i$ does not depends on the properties of the metric and is identical to the pure Cartesian form.

\subsubsection{Overall integration scheme}

The main computing steps per time iteration can be summarized as follow, in this order:\\

\noindent At time $t^n$, known quantities are: $\mathbf{x}^n$, $\mathbf{u}^{n-1/2}$, $\mathbf{E}^n$ and $\mathbf{B}^n$.
\begin{itemize}
\item Push the particle momenta: $\mathbf{u}^{n-1/2}\rightarrow\mathbf{u}^{n+1/2}$ using $\mathbf{E}^n$, $\mathbf{B}^n$.
\item Update the particle position: $\mathbf{x}^{n} \rightarrow \mathbf{x}^{n+1}$ using $\mathbf{u}^{n+1/2}$.
\item Deposit the currents: $\mathbf{J}^{n+1/2}$ using $\mathbf{x}^{n}$ and $\mathbf{x}^{n+1}$.
\item Half-push $\mathbf{B}^n \rightarrow \mathbf{B}^{n+1/2}$ using $\mathbf{E}^{n}$.
\item Full push $\mathbf{E}^n \rightarrow \mathbf{E}^{n+1}$ using $\mathbf{B}^{n+1/2}$ and $\mathbf{J}^{n+1/2}$.
\item Half-push $\mathbf{B}^{n+1/2} \rightarrow \mathbf{B}^{n+1}$ using $\mathbf{E}^{n+1}$.
\end{itemize}
Final state: $\mathbf{x}^{n+1}$, $\mathbf{u}^{n+1/2}$, $\mathbf{E}^{n+1}$ and $\mathbf{B}^{n+1}$.

\subsection{GRPIC}\label{sect::GRPIC}

The GRPIC implementation in \zpp\ is based on \citet{2019PhRvL.122c5101P} which assumes a stationary metric. In this section and in Sect.~\ref{sect::wald}, we use the classical convention $G=c=M=1$, where $M$ is the black hole mass, $(-,+,+,+)$ for the signature of the metric, Greek indices for 4-dimensional quantities (e.g., $\mu$), and Latin indices for 3-dimensional spatial elements (e.g., $i$).

\subsubsection{3+1 formalism and metric}

To preserve most of the code architecture and algorithms, it is convenient to use the $3+1$ formulation of general relativity \citep{1986bhmp.book.....T, 2007gr.qc.....3035G}. This approach consist in defining an absolute coordinate time $t$, which serves here as the simulation time, and an absolute three-dimensional space mapped by the spatial metric $h_{ij}$, and the coordinates $x^i$ which serves as the fixed simulation grid. In the $3+1$ formalism, the space-time interval is expressed as
\begin{equation}
ds^2 = g_{\mu\nu} dx^\mu dx^\nu = -\alpha^2 dt^2 + h_{ij} (dx^i + \beta^i dt) (dx^j + \beta^j dt),
\end{equation}
where $g_{\mu\nu}$ is the 4-dimensional metric,  $\alpha$ is the lapse function, and $\beta^i$ is the shift vector. To measure meaningful physical quantities and to gain in physical intuition, fiducial observers (FIDO) are defined at every point in space where they are locally at rest. In this framework, the lapse function represents the gravitational redshift factor or the ratio between the FIDO proper time and the time measured by an observer at infinity. The shift vector gives the 3-velocity at which the FIDO slide through the fixed spatial coordinates. In what follows, we refer to physical quantities those measured by FIDO. Although coordinate-based quantities have no physical meaning, they are also needed in the implementation.

\subsubsection{Particle pusher}

The $3+1$ equation of motion of a charged particle in the presence of the Lorentz force is given by \citep{2019PhRvL.122c5101P, 2019ApJS..240...40B}
\begin{equation}
\small\medmuskip=2mu plus 1mu\thickmuskip=3mu plus 1.5mu\mathsurround=0pt
\frac{du_i}{dt}=
-\gamma\partial_i\alpha+u_j\partial_i\beta^j
-\frac{\alpha}{2\gamma}\partial_i(h^{jk})u_ju_k
+\alpha\frac{q}{m}\Bigl(D_i+\sqrt{h}\,\epsilon_{ijk}\frac{h^{jl}u_l}{\gamma}B^k\Bigr), \nonumber
\end{equation}
\hspace{-1.0cm}
\begin{equation}
\frac{dx^i}{dt} = v^i = \alpha \frac{h^{ij} u_j}{\gamma} - \beta^i, \nonumber
\end{equation}
where $u_i$ is the normalized particle momentum, $v^i$ is the coordinate 3-velocity, $\gamma =\sqrt{1+h^{ij}u_i u_j}$ is the FIDO-measured particle Lorentz factor, $D_i$ and $B^i$ are the FIDO-measured electric and magnetic field components, respectively. On the right end side of the momentum equation, the first three terms represent metric-induced forces while the fourth term is the Lorentz force.

The numerical integration of the equations of motion is performed by splitting the action of the Lorentz force and the metric-induced terms seperately using the Strang method \citep{doi:10.1137/0705041}. The Boris pusher is used to integrate the electromagnetic term. To this end, the particle momentum and the fields must first be remapped into the locally inertial frame using tetrads. The metric-induced terms are integrated thanks to an implicit midpoint method.

\subsubsection{Maxwell solver}

Using the $3+1$ formulation of \citet{2004MNRAS.350..427K}, the time-dependent Maxwell's equations for a stationary metric (i.e., $\partial_t \sqrt{h}=0$) are given by
\begin{eqnarray}
\frac{\partial B^i}{\partial t} &=& - \frac{1}{\sqrt{h}}\epsilon^{ijk}\partial_j E_k,\\
\frac{\partial D^i}{\partial t} &=&   \frac{1}{\sqrt{h}}\left(\epsilon^{ijk}\partial_j H_k - 4\pi\sqrt{h}J^i\right),\label{ampere_gr}
\end{eqnarray}
where $E_i$ and $H_i$ are auxiliary electric and magnetic fields related to the FIDO-measured fields via
\begin{eqnarray}
E_i = \alpha D_i + \sqrt{h}\epsilon_{ijk}\beta^j B^k, \label{eq_Ei}\\
H_i = \alpha B_i - \sqrt{h}\epsilon_{ijk}\beta^j D^k. \label{eq_Hi}
\end{eqnarray}
Similarly to the flat space-time version, the electric field components $D^i$ and $E^i$ are located in the middle of cell edges, and the magnetic field components $B^i$ and $H^i$ are located at the center of cell faces. This configuration allows one to use the classical flat space-time finite-difference time-domain methods to evolve the fields \citep{1966ITAP...14..302Y}, with some precautions. Indeed, the constitutive equations Eqs.~(\ref{eq_Ei})-(\ref{eq_Hi}) mix electric and magnetic field components which are defined at different locations on the Yee lattice. Hence, spatial averaging is necessary to maintain second-order accuracy and stability of the code. In the $3+1$ formulation, the Courant-Friedrichs-Lewy condition can be generalized to the following expression
\begin{equation}
\Delta t \left( \alpha\sqrt{\frac{h^{ij}}{\Delta x^i \Delta x^j}} + \frac{\beta^i}{\Delta x^i}\right) \leq 1,
\end{equation}
where $\Delta x^i$ is the cell size along the $x^i$-direction.

\subsubsection{Current deposition}

The same argument as for curvilinear coordinates can be made. Since the source term in Eq.~(\ref{ampere_gr}) requires $\sqrt{h}J^i$, Cartesian-like charge-conserving deposition schemes such as ZigZag can be applied without modifications \citep{2026ApJS..285...12G}. The current $J^i$ should be interpreted as coordinate based, and it is related to the FIDO-measured current, $j^i$, via
\begin{equation}
J^i = \alpha j^i- \rho \beta^i,
\end{equation}
where $\rho = \boldsymbol{\nabla}\cdot\mathbf{D}/4\pi$ is the FIDO-measured charge density.

\subsubsection{Overall integration scheme}

In the GRPIC implementation of \zpp, the main computing steps per time iteration are the following:\\

\noindent At time $t^n$, known quantities are: $\mathbf{x}^{n+1/2}$, $\mathbf{u}^{n}$, $\mathbf{B}^{n-1}$, $\mathbf{D}^{n-1/2}$, $\mathbf{B}^{n}$, $\mathbf{D}^{n+1/2}$, and $\mathbf{J}^{n}$.
\begin{itemize}
\item Compute $\mathbf{B}^{n-1/2} = \left(\mathbf{B}^{n} + \mathbf{B}^{n-1}\right)/2$.
\item Compute $\mathbf{D}^{n} = \left(\mathbf{D}^{n+1/2} + \mathbf{D}^{n-1/2}\right)/2$.
\item Compute $\mathbf{E}^{n} = \alpha \mathbf{D}^{n} + \boldsymbol{\beta}\times \mathbf{B}^{n}$.
\item Push $\mathbf{B}^{n+1/2} = \mathbf{B}^{n-1/2} - \Delta t\left(\boldsymbol{\nabla}\times \mathbf{E}^{n}\right)$.
\item Compute $\mathbf{E}^{n+1/2} = \alpha \mathbf{D}^{n+1/2} + \boldsymbol{\beta}\times \mathbf{B}^{n+1/2}$.
\item Push $\mathbf{B}^{n+1} = \mathbf{B}^{n} - \Delta t\left(\boldsymbol{\nabla}\times \mathbf{E}^{n+1/2}\right)$.
\item Compute $\mathbf{B}^{n+1/2} = \left(\mathbf{B}^{n+1} + \mathbf{B}^{n}\right)/2$.
\item Push the particles $\mathbf{x}^{n+1/2}\to \mathbf{x}^{n+3/2}$ and $\mathbf{u}^{n}\to \mathbf{u}^{n+1}$ using $\mathbf{D}^{n+1/2}$ and $\mathbf{B}^{n+1/2}$.
\item Deposit the current $\mathbf{J}^{n+1}$ using $\mathbf{x}^{n+1/2}$ and $\mathbf{x}^{n+3/2}$.
\item Compute $\mathbf{J}^{n+1/2} = \left(\mathbf{J}^{n+1} + \mathbf{J}^{n}\right)/2$.
\item Compute $\mathbf{H}^{n+1/2} = \alpha \mathbf{B}^{n+1/2} - \boldsymbol{\beta}\times \mathbf{D}^{n+1/2}$.
\item Push $\mathbf{D}^{n+1} = \mathbf{D}^{n} + \Delta t\left(\boldsymbol{\nabla}\times \mathbf{H}^{n+1/2} - 4\pi \mathbf{J}^{n+1/2}\right)$.
\item Compute $\mathbf{H}^{n+1} = \alpha \mathbf{B}^{n+1} - \boldsymbol{\beta}\times \mathbf{D}^{n+1}$.
\item Push $\mathbf{D}^{n+3/2} = \mathbf{D}^{n+1/2} + \Delta t\left(\boldsymbol{\nabla}\times \mathbf{H}^{n+1} - 4\pi \mathbf{J}^{n+1}\right)$.
\end{itemize}
At the end of the time step, we have $\mathbf{x}^{n+3/2}$, $\mathbf{u}^{n+1}$, $\mathbf{B}^{n}$, $\mathbf{D}^{n+1/2}$, $\mathbf{B}^{n+1}$, $\mathbf{D}^{n+3/2}$, and $\mathbf{J}^{n+1}$.

\section{Overall code structure and programming strategy}\label{sect::code}

\subsection{Zeltron arrays and parallel loops}\label{sect::arrays}

\zpp\ is based on the {\tt Kokkos} library which aims at high-performance code portability across diverse computing hardware \citep{9485033}. This approach is particularly well suited for heterogeneous accelerated architectures, which consist of CPUs (referred to as the ``host'') and GPUs (referred to as the ``device''). CPUs are in charge of orchestrating the overall execution of the code, while the role of GPUs is to perform the bulk of the computation workload. On a CPU-only system, CPUs play both the role of the host and of the device.

In \zpp, the main physical quantities, such as the particle data or the fields, are stored in multi-dimensional arrays as {\tt Kokkos} views on the device. For convenience, we adopt the same definition of arrays as in the {\tt K-Athena} \citep{2021ITPDS..32...85G} and the {\tt Idefix} \citep{2023A&A...677A...9L} codes, which consist in defining arrays as C++ templates and aliases of {\tt Kokkos} views, here named as {\tt ZeltronArrayND}, where $N=1$, $2$, $3$, $4$ is the array dimension. Grid-based quantities, such as currents and fields, are defined as 3D Zeltron arrays regardless of the simulation dimensions. Particle arrays are 2D where the first dimension gives the particle index in the list, and the second dimension gives the particle properties. Each particle is characterized by 8 numbers in this precise order: its position $(x,y,z)$ and momentum $(u_x, u_y, u_z)$, its weight $w$, and a unique tag number for particle identification.

These arrays can then be manipulated efficiently in parallel by multiple threads contained in the device. This operation is done in parallelized loops (also referred to as ``kernels'') via the {\tt Kokkos::parallel\_for} object. Here again, we adopt the convention of {\tt K-Athena} and {\tt Idefix} by defining the {\tt zeltron\_for} object which can be used for instance for a 1D loop as
\begin{verbatim}
// Start a parallelized 1D loop on the device
zeltron_for("loop", i1, i2, KOKKOS_LAMBDA(int i)
{
    // Do something with the index i
});
\end{verbatim}
Similarly, a {\tt zeltron\_reduce} object is defined to perform parallel reductions on a Zeltron array by multiple threads on the device.

Certain operations within parallelized loops must be handled carefully if multiple threads access and update the same dataset. For example, this applied to the current deposition step where multiple particles can contribute to the same cell. To ensure these operations are performed safely, meaning without data loss or race conditions between threads, we use atomic operations via the {\tt Kokkos::atomic\_add} object.

\subsection{MPI exchanges}\label{sect::MPI}

In addition to parallelized loops which allow an efficient distribution of the workload within the device threads, \zpp\ can be executed on an arbitrary number of nodes thanks to the MPI library. To this end, we use a standard decomposition of the simulation spatial domain into subdomains, each of which are managed by an MPI process. For a CPU execution, an MPI process corresponds to a core, while for a GPU execution an MPI process is often attributed to the whole GPU (see Sect.~\ref{sect::device}). During each time step, every MPI process updates particles and fields in its subdomain, then exchanges data with neighbors via direct device-to-device MPI communications, bypassing the host. Domain decomposition is possible in 1D, 2D, or 3D, with up to 2, 8, or 26 neighboring MPI processes, respectively. Communications take place in the ghost cell layer surrounding each subdomain. In contrast to grid-based data, particle arrays in each MPI subdomain may grow or shrink over time. To prevent frequent and expensive reallocations in memory, particle arrays are allocated with a fixed extra capacity after each reallocation.

\subsection{Boundary conditions}\label{sect::boundaries}

A set of standard boundary conditions are implemented in \zpp. For the fields, implemented boundary conditions are:
\begin{itemize}
\item Periodic: the field value at the boundary is matched with the opposite side's value of the domain.
\item Reflective: the boundary is treated as a perfect conductor, meaning that the tangential component of the electric field and the perpendicular component of the magnetic field should vanish at the boundary.
\item Zero gradient: the field value at the boundary is matched with the previous cell's value.
\item Absorbing: a resistive layer with a prescribed conductivity profile is implemented to exponentially damp the field according to \citet{2015MNRAS.448..606C}. This prescription is meant to model a perfectly open boundary and is similar to a 1D perfectly matched layer \citep{1994JCoPh.114..185B}.
\item Axis: apply axial symmetry for spherical and cylindrical simulations.
\item Anchored: smoothly absorbs any field perturbation and enforces the initial configuration.
\end{itemize}
For the particles, implemented boundary conditions are:
\begin{itemize}
\item Periodic: the particle is moved to the opposite side of the domain.
\item Reflective: the particle momentum is perfectly reflected at the boundary leading to an inversion of the parallel component of the momentum with respect to the boundary normal, $\mathbf{u_{\parallel}}\leftarrow - \mathbf{u_{\parallel}}$.
\item Absorbing: the particle weight is set to zero and then deleted from memory. If the particle is within a field damping layer, a gradual damping of the particle weight is applied according to \citet{2022PhRvE.106d5306L}.
\end{itemize}
In addition to these generic options, there are also specific boundary conditions defined within setups such as volumetric plasma injection, or time-dependent surface field conditions (see Sect.~\ref{sect::benchmarks}).

\subsection{Input and output}\label{sect::IO}

From the user frontend, a simulation is fully controlled by the entries in the {\tt input\_parameters.ini} file, which is read at runtime. Entries can be numbers or strings. In addition to a set of numerical and physical parameters, the user can also select the setup from a list of predefined configurations without the need for recompilation. This behavior is possible thanks to the use of C++ polymorphism which allows to activate parts of the code at run time by defining a base virtual setup class and as many derived classes for the implementation of a specific setup. Similarly, polymorphism allows the user to choose between the PIC or the GRPIC implementations via derived classes for the field solver and the particle pusher. In other words, the same code executable can be used to run all setups and physical modules implemented in \zpp.

Simulation data are analyzed during runtime by built-in tools. Instead of dumping the full particle array, fluid-like quantities are reconstructed on the grid, such as number densities and the stress-energy tensor, along with particle energy spectra. A subset of particle trajectories can also be stored to disk to provide a refined view of particle acceleration history. All grid-based quantities, including fields and currents, are subsampled by a user-defined factor in each direction before being written to disk, in order to reduce storage requirements if needed. Data residing in device memory are first copied to host memory using the {\tt Kokkos::deep\_copy} function, after which the host writes the data in parallel to disk using MPI\_IO. Output files are stored in a binary format with a {\tt .zpp} extension. If checkpointing, \zpp\ writes the full particle and electromagnetic field arrays to disk for simulation restart.

\section{Performance study}\label{sect::performance}

The performance of PIC codes is usually measured in terms of the number of particles being pushed per unit of execution time. It can also be characterized as the time required to move a single particle per time step. Note that in this section both metrics are employed and measured with respect to a computing unit which can be a CPU core, a full CPU or GPU, or a compute node. Before presenting the overall code performance, we begin this section with discussing the impact of particle sorting on performance.

\subsection{Impact of particle sorting on performance}\label{sect::sorting}

The particle-mesh operations performed for each particle at each time step (i.e., current deposition and field interpolation) represent a large fraction of the compute time. To maintain good performance, the particle ordering in memory should match their positions on the grid to minimize the use of cache memory access. In concrete terms, this means that when looping over the particle array, there is no need to reload the field and current density values if the particles are located in the same or neighboring cells during the interpolation and deposition steps. While particles can be well ordered initially, the evolution of the system in time often leads to significant particle mixing, and thus degrades performance. This is particularly critical for collisionless relativistic plasmas where particles can move nearly at the speed of light through the grid. To mitigate this effect, the particle array must be sorted in memory periodically \citep{MYERS2021102833, 2022ITPDS..33..952B}.

In \zpp, particle sorting is achieved efficiently directly on the device in three steps: (1) count the number of particles in each cell using {\tt Kokkos::atomic\_add} operations, (2) compute the cumulative distribution (prefix sum) using a {\tt Kokkos::parallel\_scan} operation, and then (3) infer the new particle index based on their position on the grid. Although efficient, this procedure comes at a numerical cost which should be compared to the gain of performance obtained by sorting the particles. To determine the optimal frequency at which particle sorting should be applied, we consider a configuration in which particles are relativistically moving in random directions to maximize mixing. For this test and the following ones presented in this Sect.~\ref{sect::performance}, we use a periodic box in flat space time uniformly filled with a plasma of electron-positron pairs following a Maxwell-J\"uttner distribution of dimensionless temperature $k_{\rm B}T/m_{\rm e} c^2=0.5$. We consider 1D, 2D and 3D spatial dimensions, keeping the velocity space three-dimensional in all cases. The number of particles per cell is fixed at $16$, and the number of grid cells is adjusted according to the dimensionality so that all simulations contain the same total of $2.68 \times 10^8$ particles. These runs were performed on one AMD MI250x GPU node that is composed of 4 physical GPUs, or 8 GCDs each of them corresponding to an MPI processes. MPI domain decomposition is performed in all available directions, meaning $8$ in 1D, $4 \times 2$ in 2D and $2 \times 2 \times 2$ in 3D.

\begin{figure}
\centering
\includegraphics[width=8cm]{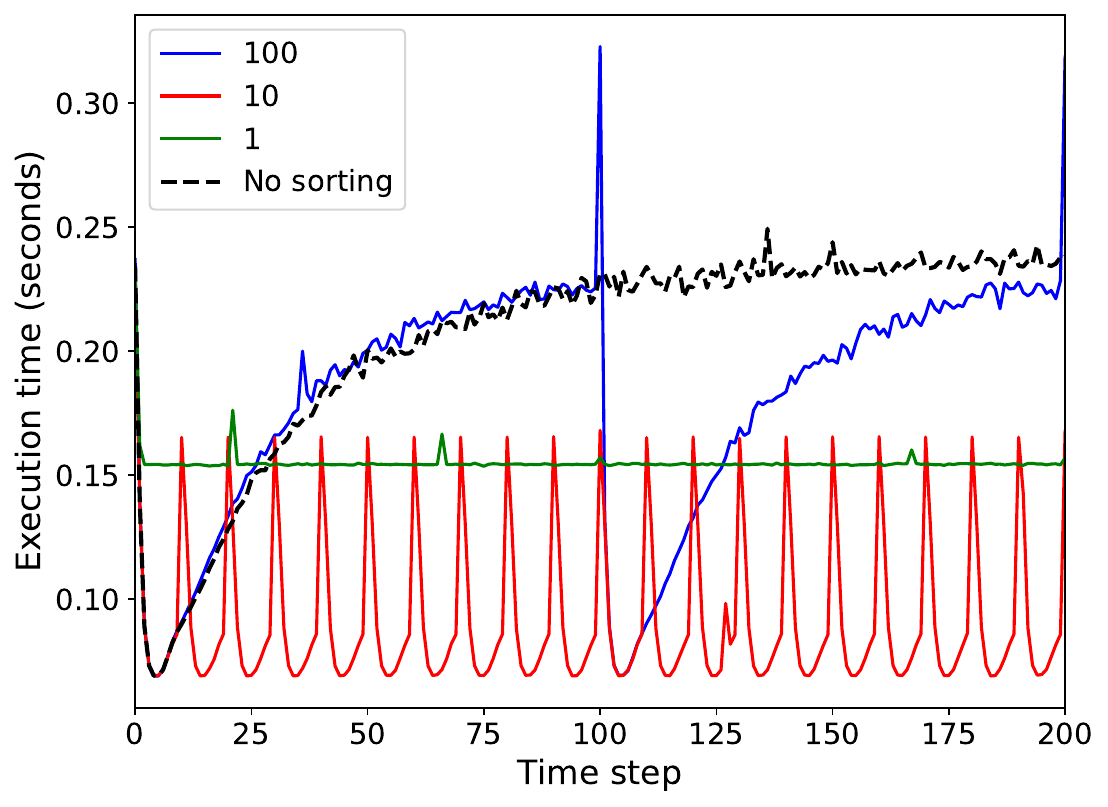}
\caption{Time evolution of the execution time per time step for different particle sorting interval (in number of time steps) for a 2D simulation filled with particles moving in random directions. After each sorting step, the performance of the simulation increases thanks to the optimal memory alignment between the particles and the grid. Performance then degrades as particles travels through the box. This test was performed on one MI250x GPU node.}
\label{fig::fig_sorting_time}
\end{figure}

\begin{figure}
\centering
\includegraphics[width=8cm]{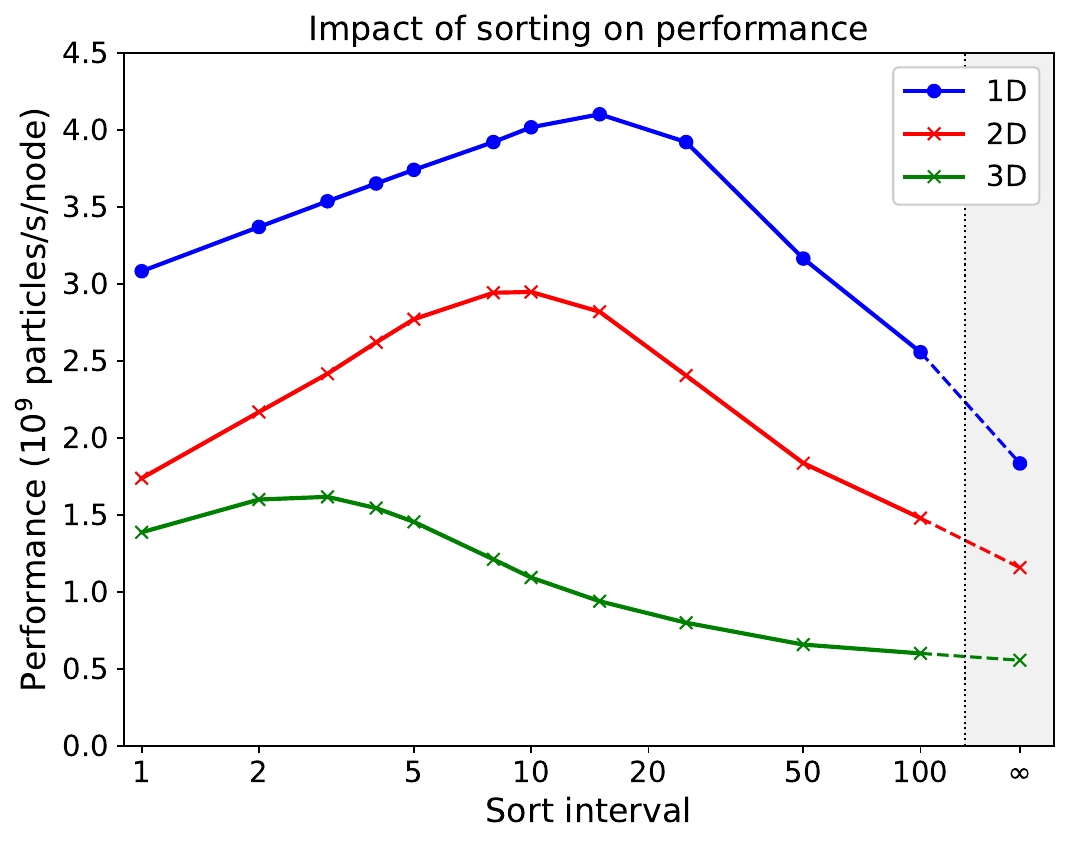}
\caption{\zpp\ performance in 1D, 2D, and 3D as a function of the particle sorting interval on a MI250x GPU node. The shaded area represents the case where sorting is never applied.}
\label{fig::fig_sorting_perf}
\end{figure}

Figure~\ref{fig::fig_sorting_time} shows the evolution of the compute time per time step for the 2D run. If no sorting is applied, we can see that the simulation performance rapidly degrades by a factor $\approx 3$, reaching a plateau after only a 100 time steps. This saturation corresponds to the regime where particles are sufficiently mixed so that particles are no longer neighbors on the grid. If applied at each time step, the computing time is stable and represents a $30\%$ improvement. In 2D, the optimal gain of performance is obtained if particle sorting is applied every $10$ time steps, representing a factor $\gtrsim 2$ increase compared to the no-sorting case. This gain of performance is comparable in 1D and in 3D, but the optimal sorting frequency increases with the simulation dimension, ranging from $1$ application every $15$ steps in 1D up to $1$ every $3$ in 3D (Figure~\ref{fig::fig_sorting_perf}). We also tested a relativistic cold beam configuration. Particle sorting remains beneficial in this case, and the optimal sorting frequency is nearly unchanged. We set these optimal particle sorting frequencies to all the performance tests presented in what follows.

\subsection{Impact of dimensions and PIC vs GRPIC performance}\label{sect::dimension}

\begin{figure}
\centering
\includegraphics[width=8cm]{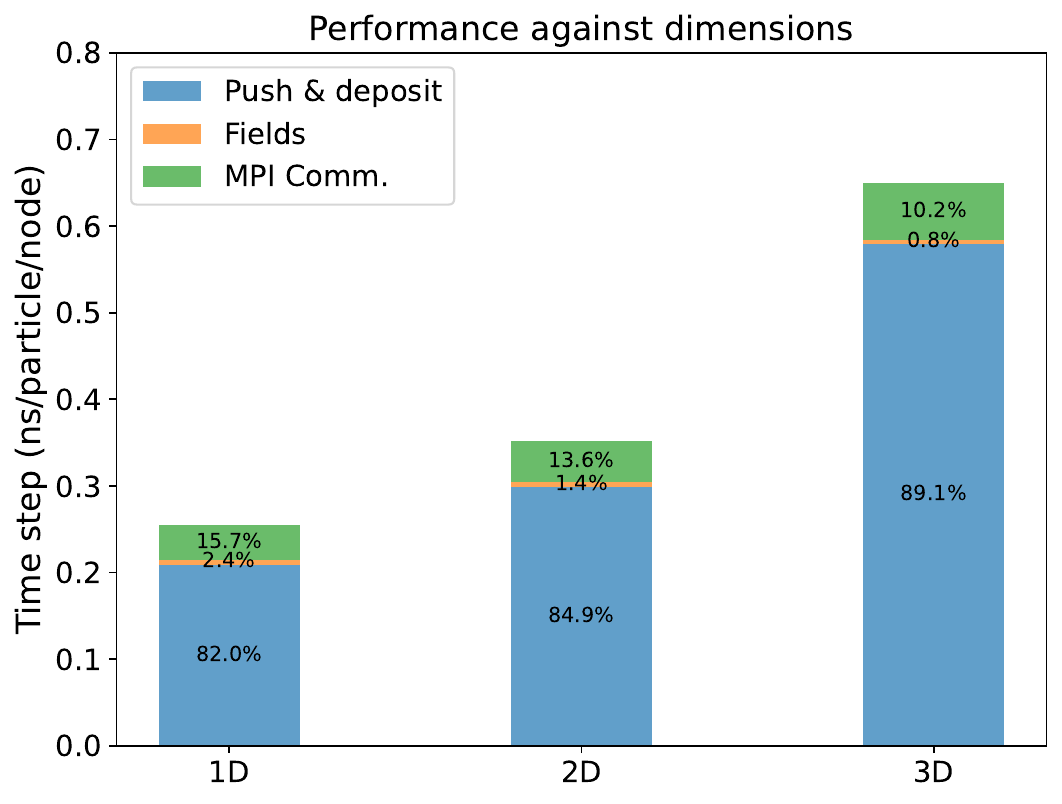}
\caption{Time step compute time per particle per MI250x GPU node in nanoseconds in 1D, 2D and 3D. The area covered in each histogram represents the share in percents of the particle pusher and deposition step (blue), the field solver (orange), and the MPI exchanges (green) in the full compute time.}
\label{fig::fig_dim_perf}
\end{figure}

\begin{figure}
\centering
\includegraphics[width=8cm]{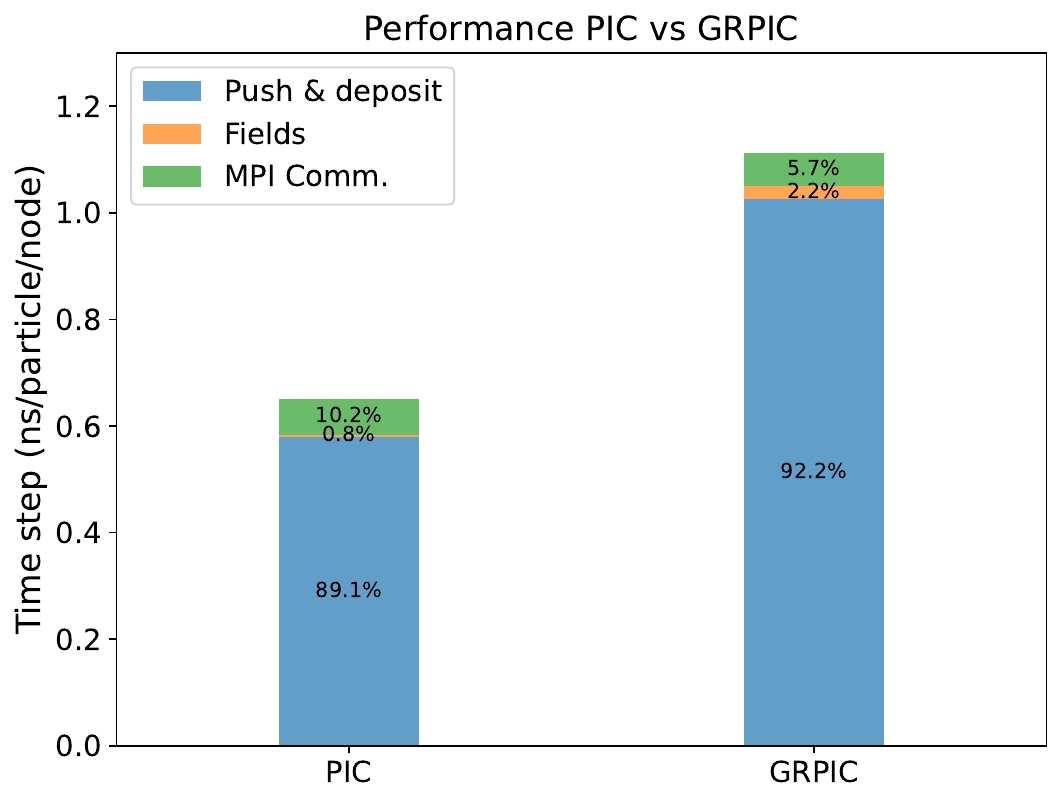}
\caption{Performance comparison between the PIC and the GRPIC implementations in 3D.}
\label{fig::fig_SRGR_perf}
\end{figure}

As shown in Figure~\ref{fig::fig_sorting_perf}, the performance of the code decreases as the simulation dimension increases. This is not surprising since the number of operation, in particular during the deposition and interpolation steps, increases with the number of dimensions. Figure~\ref{fig::fig_dim_perf} shows the full time step duration divided by the total number of particles in the simulation. More than $80\%$ of the time step duration is spent in the particle pusher and current deposition steps. MPI exchanges between subdomains account for most of the remaining time, while the field solver represents a few percents at most. The compute time per particle per node ranges from about $0.26$ns in 1D, to $0.35$ns in 2D, and to $0.65$ns in 3D. This translates into $4\times 10^9$ (1D), $2.8\times 10^9$ (2D) and $1.5\times 10^9$ (3D) particles pushed per time step per node. These values are comparable to other modern PIC codes ported on GPUs \citep{MYERS2021102833, 2022ITPDS..33..952B, 2026ApJS..285...11H}. The inclusion of general relativistic effects also affect the code performance because of the more complex field and particle solvers as shown in Sect.~\ref{sect::GRPIC}. Figure~\ref{fig::fig_SRGR_perf} shows that the GRPIC implementation is about $1.7$ times slower than PIC.

\subsection{Weak scaling test}\label{sect::weak}

\begin{figure}
\centering
\includegraphics[width=7.5cm]{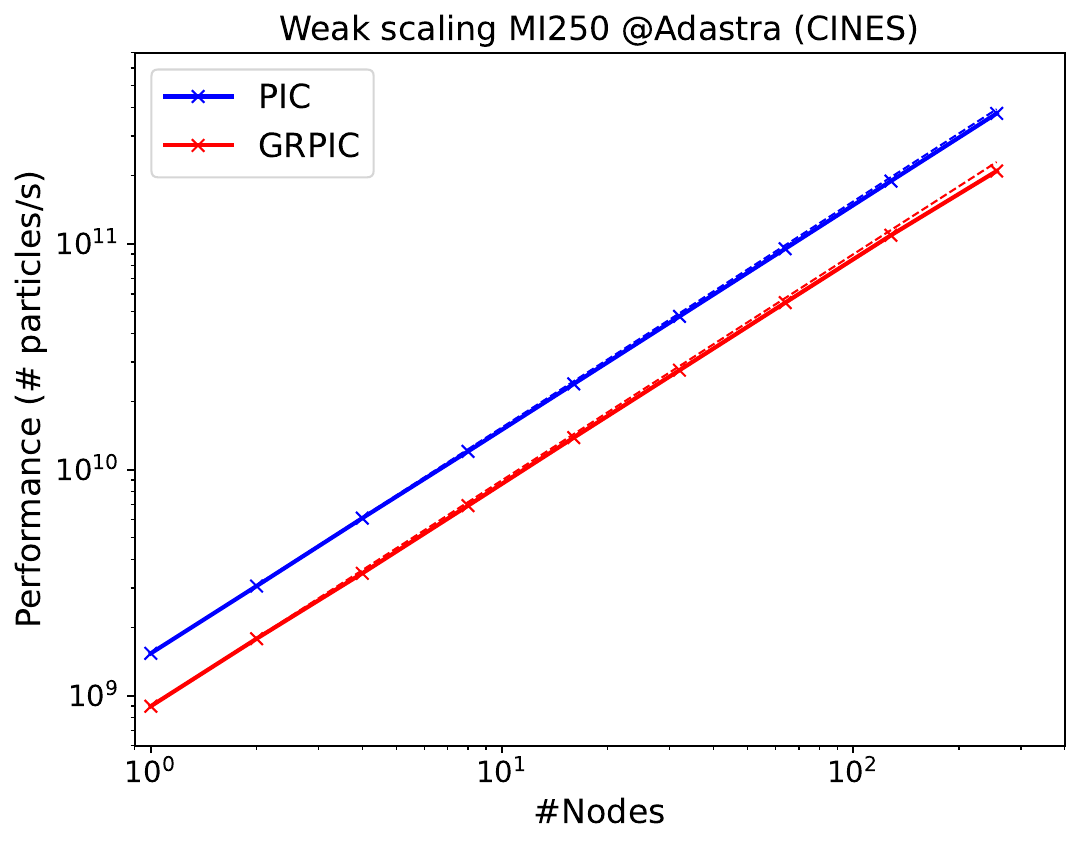}
\caption{Weak scaling test of \zpp\ on the MI250x partition at the Adastra supercomputer. The domain size per node is $256^3$ cells and $16$ particles per cell. Perfect scaling laws are shown for both the PIC (blue line) and the GRPIC (red line) implementations by the dashed lines.}
\label{fig::fig_weak_scaling}
\end{figure}

To measure the code parallel efficiency on multiple compute nodes, we perform a weak scaling test starting with the 3D run configuration already analyzed on a single node which is composed of $256^3$ cells. From there, we expand the domain size and the number of nodes by the same amount, while keeping the number of particles per cell the same to ensure that each node manages the same number of particles. The largest domain size performed for this test corresponds to a full domain size of $2048 \times 2048 \times 1024$ cells and $6.8 \times 10^{10}$ particles shared amongst 256 nodes (1024 GPUs). Figure~\ref{fig::fig_weak_scaling} shows the total number of particles processed by the code per second as a function of the number of nodes. \zpp\ presents an excellent scaling efficiency in both the PIC and the GRPIC implementations.

\subsection{Performance per computing device type}\label{sect::device}

\begin{figure}
\centering
\includegraphics[width=7.5cm]{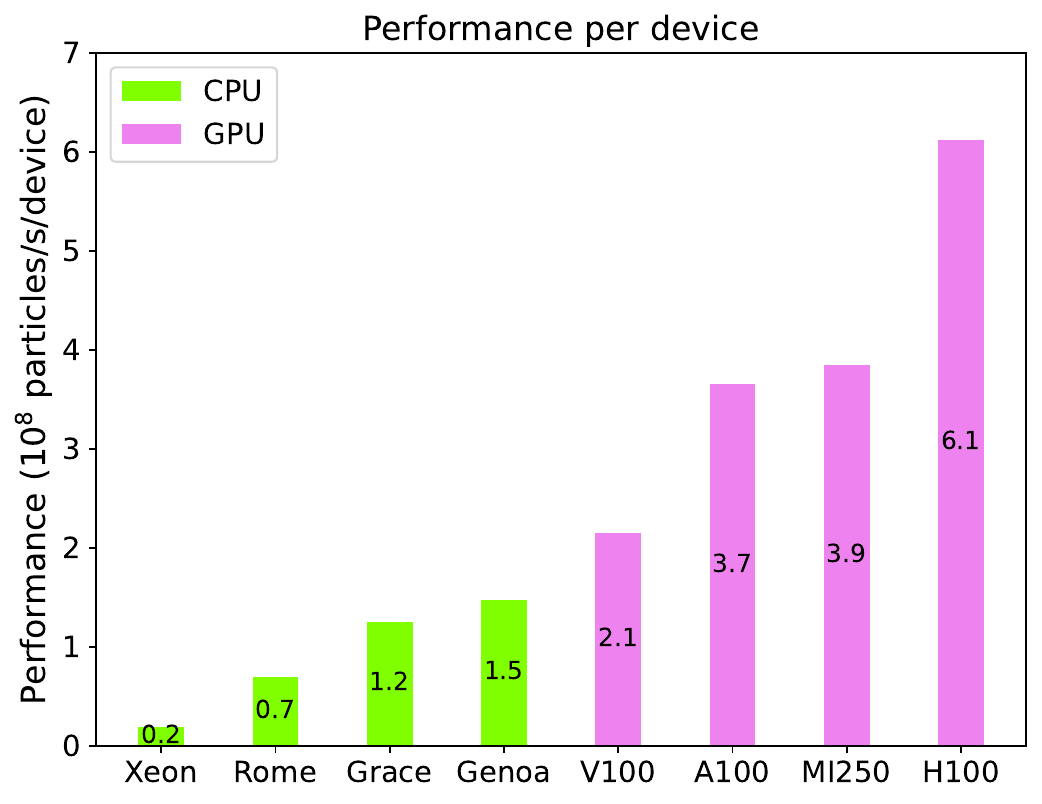}
\includegraphics[width=7.5cm]{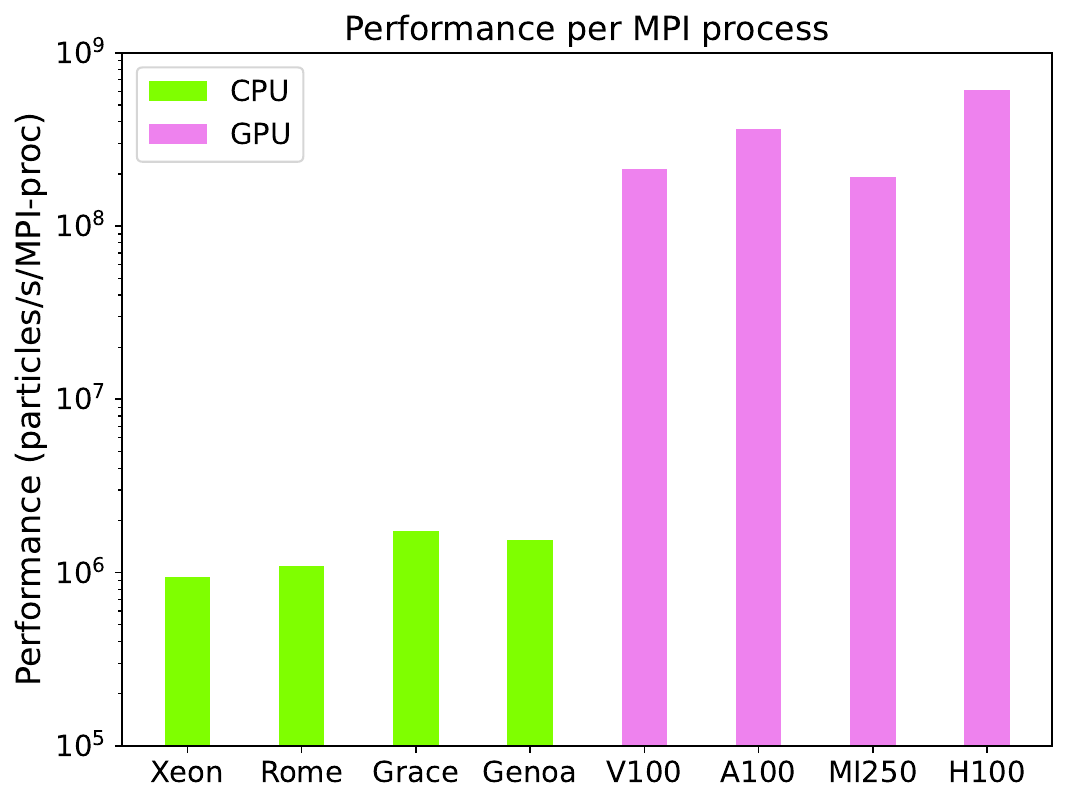}
\caption{Top: \zpp\ performance on a single computing device, CPUs in chartreuse green, and GPUs in violet. Bottom: Same as above but normalized to the number of MPI process for each architecture.}
\label{fig::fig_device_perf}
\end{figure}

\zpp\ also ran successfully on NVIDIA V100, A100 and H100 GPUs with excellent performance and scaling efficiency. The speedup is about $\times 1.75$ between a V100 and an A100 GPU, and about the same speedup factor is reported between an A100 and H100 GPU, and hence a $\times 3$ speedup is observed between an V100 et a H100 (see top panel in Figure~\ref{fig::fig_device_perf}). These gains of performance align more closely with the increase in memory bandwidth than with the increase in compute power between GPUs. This strongly suggests that the execution is mainly memory-bound for the configuration tested here. MI250x GPUs slightly outperforms A100 GPUs. Thanks to the Kokkos library, it is possible to execute the code on CPU-based architectures. \zpp\ was tested on AMD Rome and AMD Genoa CPUs, on Intel Xeon Gold CPUs, and on NVIDIA Grace ARM CPUs. The same weak scaling test as shown in Figure~\ref{fig::fig_weak_scaling} was performed successfully up to 256 nodes on the TGCC Joliot Curie Rome partition, each node being composed of 2 AMD Rome CPUs or 128 cores. Figure~\ref{fig::fig_device_perf} compares the code performance for all the CPU and GPU architectures tested in this paper.

If one compares a full CPU to a GPU, the speedup factor ranges from about $\times 1.4$ between a Genoa CPU and a V100, up to about $\times30$ between and Xeon Gold CPU and a H100 GPU. However, it can sometimes be more useful to compare the speedup factor in terms of MPI process which is often the metric used by supercomputing centers. Since an MPI process is mapped onto each CPU core, the performance per CPU core is about $10^6$ particles/s for all CPU architectures (accounting for $20$ cores in Xeon Gold, $64$ cores in Rome, $72$ cores in Grace, and $96$ cores in Genoa). In contrast, a single MPI process is assigned to a full GPU (except for the MI250x for which we can map 2 MPI processes). Therefore, if normalized to the number of MPI processes, the performance of GPUs can outperform CPU cores by a factor $\times 200$ to $\times 600$ for an H100 GPU (see bottom panel in Figure~\ref{fig::fig_device_perf}).

\section{Benchmarks}\label{sect::benchmarks}

This section presents a series of classical benchmarks for both the PIC and the GRPIC implementations to demonstrate the code physical reliability and accuracy. It also serves as a showcase of ready-to-use setups that can be used as starting points for more advanced numerical studies.

\subsection{Weibel instability}\label{sect::weibel}

The Weibel instability kicks in when two counter-streaming plasma beams interpenetrate \citep{2010PhPl...17l0501B, 2017PhRvE..95b3203G}. It results in the fragmentation of the plasma beams into thin and elongated filaments carrying electric currents which in turn generates small-scale magnetic fields \citep{1999ApJ...526..697M}. This instability is particularly important for mediating the formation of relativistic weakly magnetized shocks by generating strong plasma turbulence near the shock front. This turbulence also plays the role of scattering sites for non-thermal particle acceleration \citep{2008ApJ...682L...5S}.

In this Section, we consider two unmagnetized ($B=0$) identical plasma beams composed of electron and positron pairs moving in the $\pm x$-direction. The simulation domain is a 2D Cartesian box in space and 3D in velocity space. Boundary conditions are periodic in all directions. It is composed of $512^2$ cells and the initial plasma is injected with $64$ particles per cell. The electron skin depth is resolved by 10 cells, and it is defined as $d_{\rm e} = \sqrt{m_{\rm e} c^2/4\pi n_0 e^2}$, where $e$, $m_{\rm e}$, and $n_0$ are the electron charge, mass, and laboratory-frame density, respectively. The beams are initially perfectly cold, moving with a 4-momentum $u_x = \pm u_0 = \pm \beta_0 \gamma_0$.

\begin{figure}
\centering
\includegraphics[width=8cm]{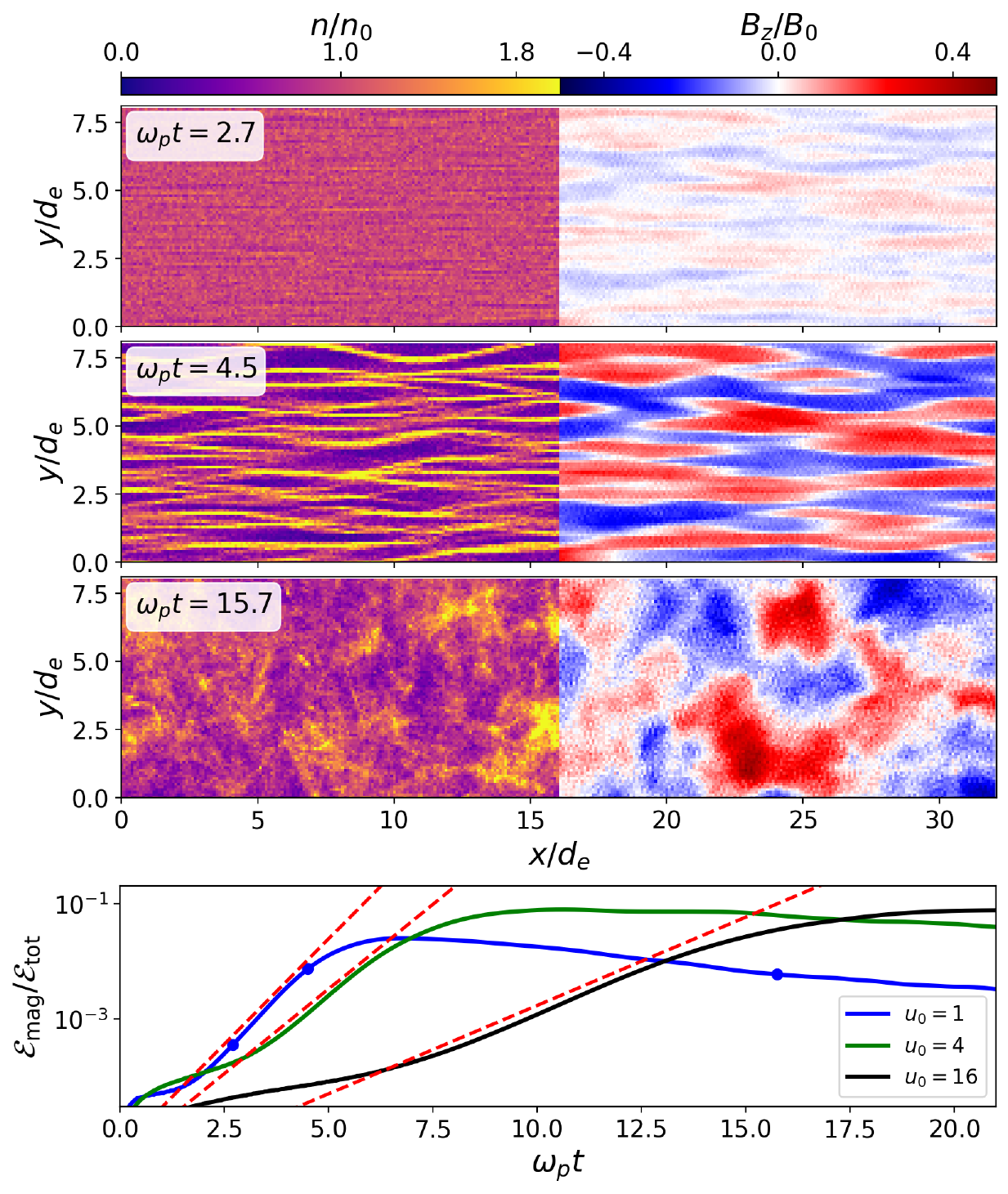}
\caption{Weibel instability setup. Top panels: Total plasma density distribution (left panels) and out-of-plane magnetic field strength (right panels, $B_z$) for three time stamps, the first two corresponding to the beginning ($\omega_{\rm p}t=2.7$) and the end ($\omega_{\rm p}t=4.5$) of the linear phase, respectively. $B_0$ is defined here as the equipartition field strength, $B_0 =\sqrt{8\pi n_0 m_{\rm e} c^2}$. The beams 4-velocity is set at $u_x = \pm u_0= \pm 1$. Bottom panel: Time evolution of the total magnetic energy, $\mathcal{E}_{\rm mag}$ normalized to the total energy of the system ($\mathcal{E}_{\rm tot}$) for $u_0=1$ (blue line), $4$ (green line) and $16$ (black line). The blue dots corresponds to the time stamps shown in the upper panels.}
\label{fig::weibel}
\end{figure}

Figure~\ref{fig::weibel} shows the time evolution of the system. In the early phases, the simulation captures the linear evolution of the instability, characterized by the formation of skin-depth thick plasma filaments elongated along the beam direction, as well as the emergence of an out-of-plane magnetic field component ($B_z$) with alternating polarity across current-carrying filaments. The growth rate of the instability, $\Gamma$, can be measured from the time evolution of the total magnetic energy in the simulation box, $\mathcal{E}_{\rm mag}\propto B^2 \propto \exp(2\Gamma t)$ (e.g., \citealt{2022A&A...664A..68N}). For two symmetric relativistic pair plasma beams, the predicted growth rate is \citep{2010PhPl...17l0501B}
\begin{equation}
\frac{\Gamma}{\omega_{\rm p}} = \beta_0\sqrt{\frac{2}{\gamma_0}},
\end{equation}
where $\omega_{\rm p} = c/d_{\rm e}$ is the laboratory-frame electron plasma frequency. The bottom panel in Figure~\ref{fig::weibel} shows a good agreement during the linear phase with the expected growth rate for $u_0=1$, $4$, and $16$. In the saturated phase the plasma is gradually thermalized and the magnetic energy decays.

\subsection{Harris layer}\label{sect::harris}

A major application of PIC simulations is the study of particle acceleration in relativistic reconnecting current sheets. The double Harris layer configuration is a standard setup to initialize a reconnecting system (e.g., \citealt{2012ApJ...754L..33C}). The initial state is an exact kinetic equilibrium where the thermal plasma pressure in the current layer balances the upstream magnetic pressure \citep{2003ApJ...591..366K}.

The simulation presented here is made of a 2D Cartesian box $(x,y)$ with periodic boundary conditions in all directions, which is possible only if two (or a multiple of two) current sheets are stacked. The first layer is located at $y=y_{14}=L_y/4$ while the second one is at $y=y_{34}=3L_y/4$, where $L_y$ is the length of the box along the $y$-direction. The magnetic field profile is given by
\begin{eqnarray}
\begin{aligned}
B_x(y) =-B_0 \tanh\left(\frac{y - y_{14}}{\delta}\right) \rm{,~if}~y < L_y /2, \\
B_x(y)=~~B_0 \tanh\left(\frac{y - y_{34}}{\delta}\right) \rm{,~if}~y > L_y /2,
\end{aligned}
\end{eqnarray}
where $B_0$ is the upstream magnetic field strength, and $\delta$ is the layer thickness. As in the Weibel test, the plasma is assumed to be composed of pure electron-positron pairs. Particles are initialized according to two distinct momentum distributions: (i) a uniform background of constant density $n_0$ following a relativistic Maxwell-J\"uttner distribution of temperature $\Theta_{\rm b} = k_{\rm B}T_{\rm b}/m_{\rm e}c^2$, where $k_{\rm B}$ is the Boltzmann constant, and (ii) a relativistic Maxwell-J\"uttner distribution drifting with a bulk velocity along the $\pm z$-direction, $v_{\rm d}=\pm \beta_{\rm d} c$, of temperature $\Theta^{\prime}_{\rm d} = k_{\rm B} T^{\prime}_{\rm d}/m_{\rm e}c^2$ in the co-moving frame. The drifting particles are concentrated within each layer according to
\begin{eqnarray}
\begin{aligned}
n(y) = n_{\rm d0} \cosh^{-2}\left(\frac{y - y_{14}}{\delta}\right) \rm{,~if}~y < L_y /2, \\
n(y) = n_{\rm d0} \cosh^{-2}\left(\frac{y - y_{34}}{\delta}\right) \rm{,~if}~y > L_y /2,
\end{aligned}
\end{eqnarray}
where $n_{\rm d0}$ is the peak density at the center of each layer given by
\begin{equation}
n_{\rm d0} = \frac{k_{\rm B} T^{\prime}_{\rm d}}{4 \pi e^2 \beta^2_{\rm d} \gamma_{\rm d} \delta^2},
\end{equation}
where $\gamma_{\rm d}=1/(1-\beta^2_{\rm d})^{1/2}$, and the layer thickness is
\begin{equation}
\delta = \frac{2 k_{\rm B} T^{\prime}_{\rm d}}{\beta_{\rm d} \gamma_{\rm d} e B_0}.
\end{equation}
For the test shown in this section, the box size is composed of $2048\times 2048$ cells with $64$ particles per cell. With a resolution of $6$ cells per $\delta$, the physical size of the box is $L_x = L_y \approx 341\delta$. The upstream plasma magnetization, $\sigma_0 = B^2_0/4\pi n_0 m_{\rm e} c^2 = 10$, while the plasma-$\beta$ parameter is $\beta_0=2\Theta_{\rm b}/\sigma_0 = 0.01$. The initial drifting speed is set to $\beta_{\rm d}=0.6$, and the co-moving temperature is fixed to $\Theta^{\prime}_{\rm d} = 1$.

\begin{figure}
\centering
\includegraphics[width=7.5cm]{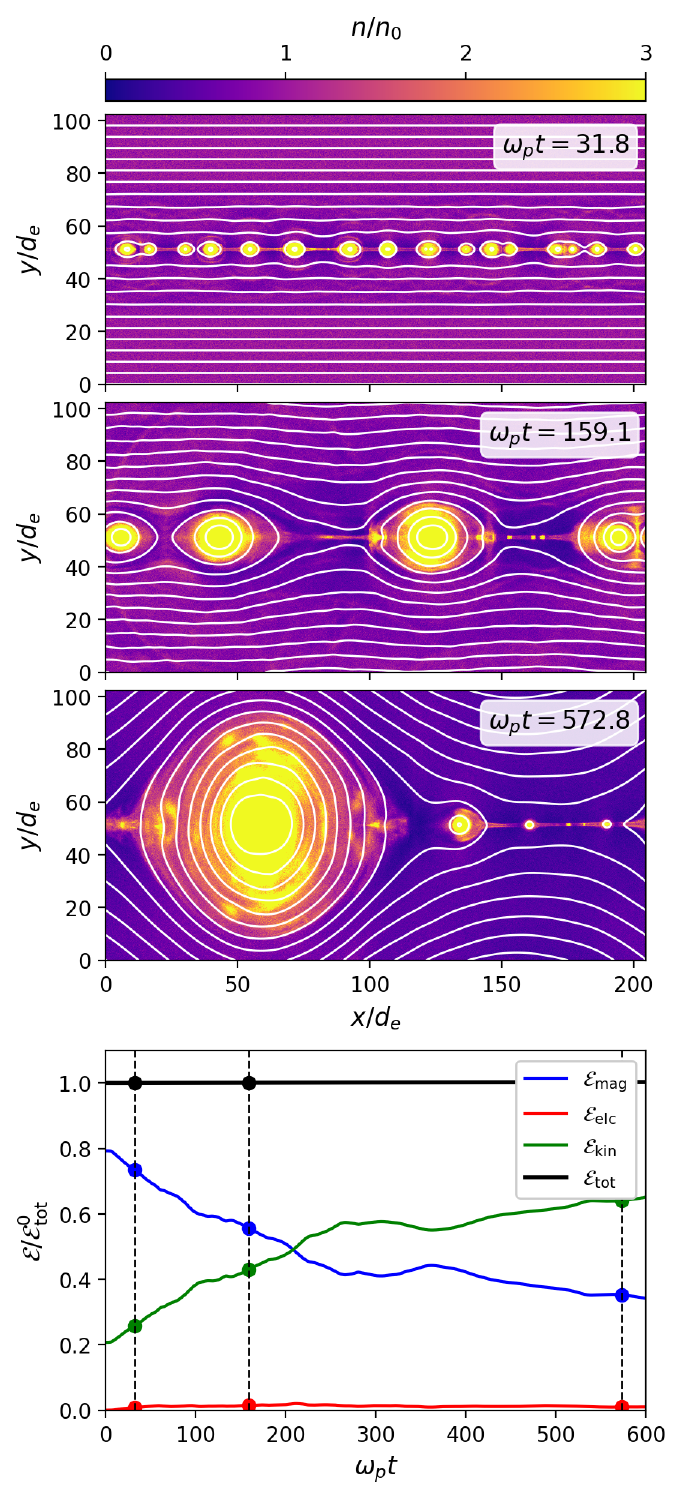}
\caption{Harris layer setup. Top panels: Total plasma density distribution zoomed-in on the bottom current layer for three time stamps, from the early phases of the tearing instability ($\omega_{\rm p}t=31.8$), to the merger-dominated phase ($\omega_{\rm p}t=159.1$), and to the saturated regime ($\omega_{\rm p}t=572.8$). White solid contours show the in-plane magnetic field lines. Bottom panel: Time evolution of the total magnetic ($\mathcal{E}_{\rm mag}$), electric ($\mathcal{E}_{\rm elc}$), and particle kinetic energy ($\mathcal{E}_{\rm kin}$), normalized to the total energy of the system ($\mathcal{E}^0_{\rm tot}$). The dots and vertical dashed lines mark the time stamps shown in the upper panels.}
\label{fig::harris}
\end{figure}

In 2D, this equilibrium is unstable to the tearing instability \citep{1979SvA....23..460Z, 2007ApJ...670..702Z, 2014ApJ...782..104C}. In the linear phase, the layer breaks up into a chain of nearly identical plasmoids. These plasmoids then merge to form bigger structures, and new ones are continuously generated from secondary layers. Figure~\ref{fig::harris} shows the time evolution of the simulation from the early phases where the first generation of plasmoids are produced, to the non-linear phase dominated by mergers. The system then reaches a new equilibrium once all plasmoids have merged into a single large one. At this stage reconnection stops. The bottom panel in Figure~\ref{fig::harris} shows the transfer of energy from magnetic to kinetic. By the end of the simulation, the total energy is conserved with an error $<0.3\%$.

\subsection{Michel monopole}\label{sect::michel}

To showcase \zpp\ capabilities to run spherical simulations, we reproduce in this section the relativistic monopole solution by \citet{1973ApJ...180L.133M} using 2D $(r,\theta)$ axisymmetric simulations. This configuration describes the dynamic of a magnetic monopole anchored into a conducting sphere rotating at the angular velocity $\Omega_{\star}$, and that is immersed into a steady force-free plasma. It is a useful model for pulsar winds \citep{2017A&A...607A.134C, 2020A&A...642A.204C}. It is also one of the few known exact solution to the so-called ``pulsar equation'' \citep{1973ApJ...182..951S, 1973ApJ...180L.133M}, which reads as
\begin{equation}
\left(1-\frac{R^2}{R^2_{\rm LC}}\right)\left(\frac{\partial^2\Psi}{\partial R^2}+\frac{\partial^2\Psi}{\partial z^2}\right)-\left(1+\frac{R^2}{R^2_{\rm LC}}\right)\frac{1}{R}\frac{\partial \Psi}{\partial R}+I\left(\Psi\right)\frac{\partial I}{\partial \Psi}=0,\hspace{-0.1em}
\label{eq_pulsar}
\end{equation}
where $z=r\cos\theta$, $R=r\sin\theta$ is the cylindrical radius, and $R_{\rm LC} = c/\Omega_{\star}$ is the light-cylinder radius where the corotation speed with the sphere equals the speed of light. $\Psi$ is the magnetic flux function, and $I$ is the poloidal electric current function which are defined as
\begin{equation}
\Psi = \int_0^{\theta} r^2 B_r \sin\theta^{\prime} d\theta^{\prime}, \quad I=RB_{\phi}.
\end{equation}
Injecting a monopolar field, $\Psi = \Psi_{\star} \left(1-\cos\theta\right)$, into Eq.~(\ref{eq_pulsar}) yields
\begin{equation}
I=-\left(\frac{\Psi_{\star}}{R_{\rm LC}}\right)\sin^2\theta,
\end{equation}
where $\Psi_{\star} = B_{\star} r^2_{\star}$, $B_{\star}$ is the magnetic field strength at the sphere surface of radius $r_{\star}$. In terms of field components, this solution is given by
\begin{equation}
\begin{aligned}
B_r &= B_{\star} \left(\frac{r_\star}{r}\right)^2, &
E_r &= 0, \\
B_\theta &= 0, &
E_\theta &= B_{\phi}, \\
B_\phi &= - B_{\star} \left(\frac{r_\star}{R_{\rm LC}}\right) \left(\frac{r_\star}{r}\right) \sin\theta, &
E_\phi &= 0.
\label{eq::Bphi_michel}
\end{aligned}
\end{equation}
The toroidal magnetic field is supported by a radial current density,
\begin{equation}
J_r = - \frac{\Omega_{\star} B_{\star}}{2\pi}\left(\frac{r_{\star}}{r}\right)^2\cos\theta.
\label{eq::Jr_michel}
\end{equation}
The outflowing Poynting flux yields a spindown power on the sphere,
\begin{equation}
L_0 = \frac{2}{3} \frac{\Psi^2_{\star}\Omega^2_{\star}}{c}.
\end{equation}

\begin{figure}
\centering
\includegraphics[width=8cm]{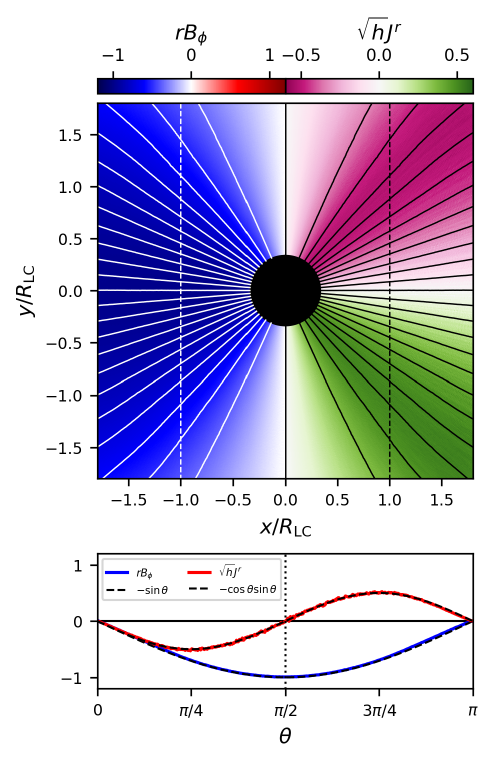}
\caption{Michel monopole setup. Top panels: Toroidal magnetic field strength ($r B_{\phi}$, left) and radial current density ($\sqrt{h} J^{\rm r}$, with $\sqrt{h}=r^2\sin\theta$, right). Solid lines show poloidal field lines, and the dashed vertical lines show the light-cylinder radius, $x=\pm R_{\rm LC}$. Bottom panel: Meridional profiles of these two quantities at the light cylinder. In this figure, the field is normalized by $B_{\star} (r_{\star}/R_{\rm LC})$, and the current by $\Omega_{\star} B_{\star}/2\pi$. The black dashed lines show the normalized force-free solution (Eqs.~\ref{eq::Bphi_michel}, \ref{eq::Jr_michel}).}
\label{fig::michel}
\end{figure}

The simulation domain extends from the sphere surface, $r_{\rm min}=r_{\star}$ up to $r_{\rm max}= 3 R_{\rm LC}$ and $R_{\rm LC}=3 r_{\star}$ in the radial direction, and from $0$ to $\pi$ along $\theta$. The mesh is uniformly spaced in $r$ and $\theta$ and is composed of $512\times 512$ cells. The box is initialized with a pure radial magnetic field in vacuum. At the inner boundary, the ideal co-rotation electric field is enforced,
\begin{equation}
\mathbf{E}= -\frac{\left(\boldsymbol{\Omega}\times\mathbf{r}\right)\times \mathbf{B}}{c},
\label{eq::corot}
\end{equation}
to set the field lines into solid rotation at the angular speed of the rotating sphere. Note that the $E_r$ component must be left free because it is offset above the surface on the Yee lattice. The outer boundary is an absorbing layer for outgoing electromagnetic waves and particles. Axial symmetry is applied to the fields on the rotation axis ($\theta=0,$ $\pi$).

The first cell above the sphere surface is constantly replenished with electron-positron pairs. Pairs are injected with the force-free $\mathbf{E}\times\mathbf{B}$-drift speed. An additional momentum is added along the radial direction, $u_0=0.5$, to facilitate pair loading along field lines. The surface density is fixed at twice the critical co-rotation density, $n_{\rm inj}= 2 n_{\rm GJ}=\Omega_{\star}B_{\star}/2\pi e c$ \citep{1969ApJ...157..869G}. The plasma magnetization at the star surface is $\sigma_{\star} = B_{\star}^2/4\pi n_{\rm inj} m_{\rm e}c^2\approx 10^3$. We use $32$ particles per cell in the injection layer. Figure~\ref{fig::michel} presents the time-averaged configuration obtained once the box is filled with plasma and once a quasi steady-state is established. The simulation reproduces Michel's monopole with very good accuracy.

\subsection{Cylindrical jet}\label{sect::jet}

\begin{figure}
\centering
\includegraphics[width=8cm]{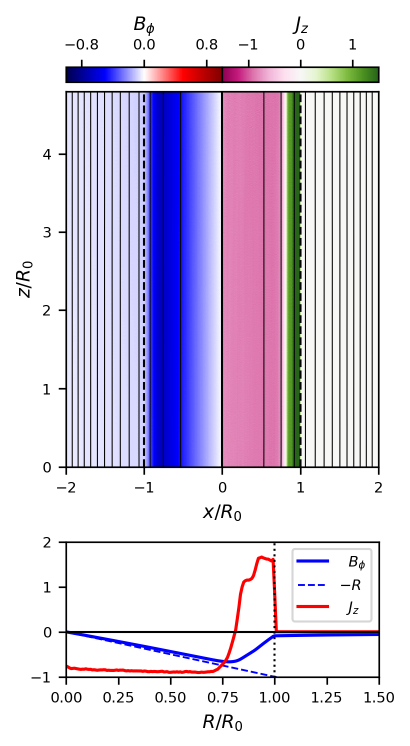}
\caption{Cylindrical jet setup. Top panels: Toroidal magnetic field strength ($B_{\phi}$, left) and axial current density ($J_{\rm z}$, right). Solid lines show poloidal field lines, and the dotted vertical lines show the outer edge of the rotating disk, $x=\pm R_0$. Bottom panel: Radial profiles averaged between $z=0$ and $z=2R_0$. In this figure, the field is normalized by $B_0 (R_0/R_{\rm LC})$, and the current by $\left|J_0\right|$ (Eq.~\ref{eq::jz_jet}). The blue dashed line shows the exact force-free radial magnetic field profile (Eq.~\ref{eq::Bphi_jet}).}
\label{fig::jet}
\end{figure}

Another exact solution to the pulsar equation exists for a rotating cylindrical plasma column, which can be used as a proxy for a relativistic magnetized jet or a pulsar polar cap \citep{2020PhRvL.124x5101P, 2021ApJ...919L...4C, 2026A&A...707A.316B}. Considering a conducting plate of radius $R_0$ rotating at a constant angular speed $\Omega_0$ immersed into a uniform vertical field, $B_z = B_0$, and a force-free plasma, the solution to Eq.~(\ref{eq_pulsar}) is
\begin{equation}
\Psi = \Psi_0\left(\frac{R}{R_0}\right)^2, \quad I = - \frac{2\Psi}{R_{\rm LC}},
\end{equation}
with $\Psi_0 = B_0 R^2_0 /2$ and $R_{\rm LC}=c/\Omega_0$. In field components in $(R,\phi,z)$ cylindrical coordinates, it gives
\begin{equation}
\begin{aligned}
B_R &= 0, &
E_R &= B_{\phi}, \\
B_\phi &= -B_0 \left(\frac{R}{R_{\rm LC}}\right), \label{eq::Bphi_jet}&
E_\phi &= 0, \\
B_z &= B_0, &
E_z &= 0.
\end{aligned}
\end{equation}
The toroidal field is supported by the following current density along the $z$-direction
\begin{equation}
J_0 = -\frac{\Omega_0 B_0}{2\pi},
\label{eq::jz_jet}
\end{equation}
and the disk spindown power is given by the outflowing Poynting flux along the plasma column, as
\begin{equation}
L_0 = \frac{1}{2}\frac{\Psi^2_0\Omega^2_0}{c}.
\end{equation}

To reproduce this configuration in PIC, we use 2D axisymmetric simulation in the $(R,z)$ plane with $256\times 1024$ uniformly spaced cells. The domain ranges from $R_{\rm min}=0$ to $R_{\rm max}=R_{\rm LC}/2$ in radii, and $z_{\rm min}=0$ to $z_{\rm max}=2 R_{\rm LC}$. The conducting plate lies in the $z=z_{\rm min}$ plane, but only the region within $R_0=R_{\rm LC}/4$ is set into rotation by enforcing the co-rotation electric field at the plate surface (see Eq.~\ref{eq::corot}, but the $E_z$ component must be left free on the Yee lattice). Any particle hitting this surface is absorbed. Axial symmetry is applied on the $R_{\rm min}$ boundary, while the $R_{\rm max}$ boundary is reflecting for the fields and the particles. The $z_{\rm max}$ boundary is absorbing outgoing waves and particles.

As for the monopole setup, the box is initially empty. Electron-positron pairs are continuously injected within the first cell above the rotating disk with twice the co-rotation density, $n_{\rm inj}= 2 n_{\rm GJ}$, modeled by $64$ particles per cell. This choice ensures that the solution converges towards a force-free like state. The plasma is injected according to the force-free $\mathbf{E}\times\mathbf{B}$-drift velocity augmented by a mild kick 4-momentum along the $z$-direction, $u_0=0.5$. The plasma magnetization at the base of the column is $\sigma_0=B^2_0/4\pi n_{\rm inj} m_{\rm e}c^2\approx 10^3$, and the plasma skin depth is resolved by $4$ cells. Figure~\ref{fig::jet} shows the time-average configuration of the simulation once a quasi steady-state is reached. The flow is organized in two distinct regions akin to a coaxial cable: (i) a volumetric current flowing in the core of the jet with linearly increasing toroidal magnetic field strength consistent with the force-free prediction, and (ii) a narrow layer at the outer edge of the rotating disk transporting the return current that ensures charge neutrality. The current sharply drops to zero beyond the disk radius where rotation stops.

\subsection{Wald configuration}\label{sect::wald}

The last setup presented in this paper illustrates the GRPIC implementation of \zpp. A classical benchmark is the plasma-filled Wald configuration where a spinning black hole is immersed in an asymptotically uniform magnetic field, $B_0$, that is aligned with the spin axis. The dimensionless black hole spin is parametrized by $a$, and spacetime is described by the Kerr metric in spherical Kerr-Schild coordinates ($r,\theta,\phi$). These coordinates are computationally convenient because they remain regular across the event horizon, allowing the inner boundary of the computational domain to be placed inside it.

In this work, the black hole magnetosphere is modeled with 2D axisymmetric simulations for 6 black hole spin values: $a=0.1$, $0.25$, $0.5$, $0.7$, $0.9$, and $0.95$. The numerical domain is composed of $1024\times 1024$ equally spaced cells in $r$ and $\theta$. In the radial direction, the domain ranges from $r_{\rm min}=1.01 r_g$ to $r_{\rm max}=6 r_{g}$, where $r_{g}$ is the gravitational radius, so that $r_{\rm min}$ is well inside the horizon radius, $r_{h}$, for all spin values simulated here. At the inner boundary, particles leaving the domain are absorbed and a zero-gradient condition is applied to all field components. At the outer boundary, a damping layer absorbs the fields and the particles between $r=(5.5-6)r_g$. In the $\theta$-direction, the domain extends from $\theta_{\rm min}=0$ to $\theta_{\rm max}=\pi$. Axial symmetry is applied to the field components defined on the axis, and particles crossing the axis are reflected with no loss of energy.

\begin{figure}
\centering
\includegraphics[width=8cm]{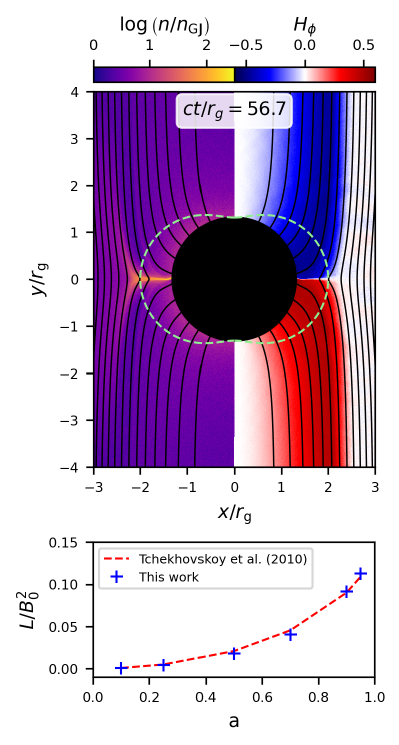}
\caption{GRPIC Wald setup. Top panels: Total plasma density normalized to the Goldreich-Julian density (left) and $H_{\phi}$ normalized to $B_0$ (right), for $a=0.95$. Solid lines show the poloidal magnetic field lines. Bottom panel: Evolution of the black-hole jet power with the spin parameter $a$ measured in the simulations (blue crosses) compared to the Blandford-Znajek prediction given by Eq.~(\ref{eq::BZ}) (red dashed line, \citealt{2010ApJ...711...50T}). The jet power reported here is measured at $r=5r_g$.}
\label{fig::wald}
\end{figure}

The simulation begins in vacuum and the field structure in terms of potential vector components is given by \citep{1974PhRvD..10.1680W}
\begin{equation}
A^{\mu}= \left(aB_0, 0, 0, \frac{B_0}{2}\right).
\end{equation}
An electron-positron pair plasma is then gradually injected into the domain following the ad-hoc procedure described in \citet{2019PhRvL.122c5101P}. To achieve a force-free like magnetosphere, fresh plasma is continuously injected between the event horizon and the outer absorbing layer if $\mathbf{D}\cdot\mathbf{B}/B^2>10^{-3}$. To avoid overloading the magnetosphere with charges, plasma injection stops if the local magnetization drops below $\sigma < 250$. Plasma is supplied with a temperature $k_{\rm B}T_{0}/m_{\rm e}c^2=0.5$ and with a density set by the fiducial Goldreich-Julian plasma density that is defined as $n_{\rm GJ} = a B_0 / 4 \pi e c$. The dimensionless field strength is $\tilde{B}_0\equiv eB_0 r_g / m_{\rm e}c^2\approx 300$. The fiducial plasma skindepth, $d_{\rm e}=(m_{\rm e} c^2/4\pi n_{\rm GJ} e^2)^{1/2}$, is resolved by 12 cells.

As the simulation goes, the magnetosphere fills up and reaches a steady state after about $t\gtrsim 30 r_g /c$ (see top panels in Fig.~\ref{fig::wald}). As expected, an equatorial current sheet forms within the ergosphere where the field reconnect and accelerate particles \citep{2019PhRvL.122c5101P}. Field lines passing through the event horizon and the ergoregion are entrained by the black hole rotation driving strong plasma currents in the form of a bipolar outflow. This pair of jets extracts the black hole angular momentum mostly in the form of a Poynting flux given by
\begin{equation}
L = \frac{1}{2}\int_0^{\pi}\left(E_{\theta}H_{\phi} - E_{\phi}H_{\theta}\right)d\theta^{\prime}.
\end{equation}
The evolution of the jet power measured in the simulation as a function of the black hole spin is consistent with \citet{1977MNRAS.179..433B} prediction. Indeed, the bottom panel in Figure~\ref{fig::wald} shows a very good agreement between the simulation results and \citet{2010ApJ...711...50T} jet power formula given by
\begin{equation}
L_{\rm BZ} \approx 0.15 \Phi_h^2 \Omega_h^2 \left(1 + 1.38 \Omega_h^2 - 9.2 \Omega_h^4\right),
\label{eq::BZ}
\end{equation}
where $\Omega_h=a/2r_{h}$ is the angular velocity of the black hole, and $\Phi_h$ is the magnetic flux passing through the black hole event horizon.

\section{Summary}\label{sect::summary}

\zpp\ is a new special and general relativistic PIC code built on the C++ Kokkos library, enabling an execution of the code on a wide range of heterogeneous hardware, from single CPU core laptops to the largest GPU-accelerated supercomputers, with near-ideal parallel efficiency. \zpp\ also achieves excellent performance, down to a fraction of a nanosecond per particle pushed per time step on the most recent GPUs. We have shown that periodically sorting the particle array in memory significantly improves the overall code performance, by up to a factor of 2. The code was validated on a wide range of benchmark problems of astrophysical relevance, in both special and general relativity and in various coordinate systems. \zpp\ offers new avenues for exploring the rapidly expanding field of relativistic plasma astrophysics.

\section{Code availability and documentation}

The public repository as well as the full documentation are available on GitHub at this url: \url{https://github.com/bcerutti/zeltron_pp}. The commits in this repository corresponds to the commits in the release branch of a private repository hosted at the Universit\'e Grenoble Alpes, where new developments are tracked before their forthcoming publication. All results reported in this study were generated using the code version corresponding to the short commit hash {\tt 2588055384} ({\tt main}). \zpp\ is distributed under the CeCILL license under French law and the rules of distribution of free software. Published works using \zpp\ should acknowledge the code and cite this work.

\begin{acknowledgements}
I am grateful to Geoffroy Lesur for his critical support in the infancy of \zpp\ development. I would also like to thank Enzo Figueiredo for his thorough beta testing of the code and his careful proofreading of the manuscript. This work was partially supported by the European Research Council (ERC) under the European Union's Horizon 2020 research and innovation program (Grant Agreement No. 863412). This project was provided with computing HPC and storage resources by GENCI at CINES, IDRIS, and TGCC thanks to the grants 2025-A0190407669 and 2026-AD010418273 on the supercomputers Adastra's MI250x and GENOA partitions; Jean Zay's CSL, V100, A100, and H100 partitions; Joliot Curie's ROME and GRACE partitions.
\end{acknowledgements}

\bibliographystyle{aa}
\bibliography{zpp}

\end{document}